\documentclass[twocolumn]{aastex63} 
\usepackage{graphicx}
\usepackage{multirow}
\usepackage[normalem]{ulem}
\usepackage{chemformula}
\usepackage[T1]{fontenc}
\usepackage{hyperref}
\graphicspath{{./}{figures/}}

\shorttitle{Super-sonic velocity broadening in inner disks}

\begin{document}

\title{Water in Protoplanetary Disks with JWST-MIRI: Supersonic Velocities at $< 1$~au, Consistent with High Turbulence}

\author[0009-0004-8022-8597]{John McCaskill}
\altaffiliation{These authors contributed equally to this work.}
\affil{Department of Physics, Texas State University, 749 N Comanche Street, San Marcos, TX 78666, USA}

\author[0000-0003-4335-0900]{Andrea Banzatti}
\altaffiliation{These authors contributed equally to this work.}
\affil{Department of Physics, Texas State University, 749 N Comanche Street, San Marcos, TX 78666, USA}

\author[0000-0002-3291-6887]{Sebastiaan Krijt}
\affiliation{Department of Physics and Astronomy, University of Exeter, Stocker Road, Exeter EX4 4QL, UK}

\author[0000-0003-4853-5736]{Giovanni Rosotti}
\affiliation{Dipartimento di Fisica, Università degli Studi di Milano, via Giovanni Celoria 16, 20133, Milano, Italy}

\author[0000-0003-3682-6632]{Colette Salyk}
\affil{Department of Physics and Astronomy, Vassar College, 124 Raymond Avenue, Poughkeepsie, NY 12604, USA}

\author[0000-0002-1103-3225]{Benoît Tabone}
\affiliation{Université Paris-Saclay, CNRS, Institut d’Astrophysique Spatiale, 91405 Orsay, France}

\author[0000-0002-0661-7517]{Ke Zhang}
\affil{Department of Astronomy, University of Wisconsin-Madison, Madison, WI 53706, USA}

\author[0000-0001-7552-1562]{Klaus M. Pontoppidan}
\affiliation{Jet Propulsion Laboratory, California Institute of Technology, 4800 Oak Grove Drive, Pasadena, CA 91109, USA}

\author[0000-0001-8240-978X]{Till Kaeufer}
\affiliation{Department of Physics and Astronomy, University of Exeter, Stocker Road, Exeter EX4 4QL, UK}

\author[0000-0001-8764-1780]{Paola Pinilla}
\affiliation{Mullard Space Science Laboratory, University College London, Holmbury St Mary, Dorking, Surrey RH5 6NT, UK.}

\author[0000-0002-0150-0125]{Jenny K. Calahan}
\affiliation{Max-Planck Institute for Astronomy (MPIA), Koenigstuhl 17, 69117 Heidelberg, Germany}

\author[0000-0003-4179-6394]{Edwin A. Bergin}
\affil{Department of Astronomy, University of Michigan, 1085 S. University Ave, Ann Arbor, MI 48109}

\author[0000-0002-5296-6232]{Mar\'{i}a Jos\'{e} Colmenares}
\affil{Department of Astronomy, University of Michigan, 1085 S. University Ave, Ann Arbor, MI 48109}

\author[0000-0003-0787-1610]{Geoffrey A. Blake}
\affiliation{Division of Geological and Planetary Sciences, California Institute of Technology, MC 150-21, Pasadena, CA 91125, USA}

\author{the JDISCS Collaboration}

\begin{abstract}
Gas dynamics play a fundamental role in disk evolution and planet formation, and obtaining measurements in inner disks is today a priority. In this work, we show that water spectra observed with JWST-MIRI now provide the opportunity to measure line broadening from the local velocity dispersion, down to 1--$10\%$ of MIRI's resolving power, from the mutual saturation of partly overlapping transitions.
We use a water spectrum from the JDISC Survey observed from the disk of CI~Tau and perform a multicomponent slab retrieval that simultaneously fits for: 1) the decoupled excitation of multiple water bands, 2) the disk-rotation Keplerian broadening, and 3) the local-motion line broadening. A significant supra-thermal velocity is clearly favored in the hotter inner disk reservoir (1000--1400~K), indicating a velocity dispersion with $\sigma \sim 4$--5~km/s. This is up to a factor of 7 larger than thermal broadening ($\sim 0.75$~km/s), demonstrating that the disk surface is highly dynamic. We introduce an empirical diagnostic for local line broadening and find that CI~Tau is consistent with several T~Tauri disks, suggesting that Mach velocities of $\sim 2$--2.5 are common at $< 1~\rm{au}$. If attributed to turbulence, this implies $\alpha \gtrsim 1$ in the disk surface at $< 0.5~\rm{au}$, consistent with an MRI-active region. Measuring the local velocity dispersion from MIRI spectra has far-reaching implications for our understanding of disk dynamics, chemistry, and planet formation, including the processes that govern accretion, dust and pebbles, and water abundance in the terrestrial-planet region. 
\end{abstract}


\section{Introduction} \label{sec: intro}
Gas dynamics play a critical role in all aspects of disk evolution and planet formation, from gas accretion and angular momentum transport, to dust coagulation and fragmentation, vertical mixing, planetesimal formation, pebble accretion, and planet migration \citep[e.g.][]{lesur24,Pascucci2023,Bai26,drazkowska2023}. While molecular inner disk winds are now spatially resolved with JWST and support MHD scenarios \citep{Pascucci25,Bajaj26,Narang26} and evidence for disk surface accretion has been proposed in a few disks \citep{najita21,Colmenares26}, a missing fundamental measurement in inner disks is that of the local gas turbulence, to test the magneto-rotational instability (MRI) and other instabilities that could be active \citep{Rosotti2023,lesur24,Bai26}.

\begin{figure*}
\centering
\includegraphics[width=1.\textwidth]{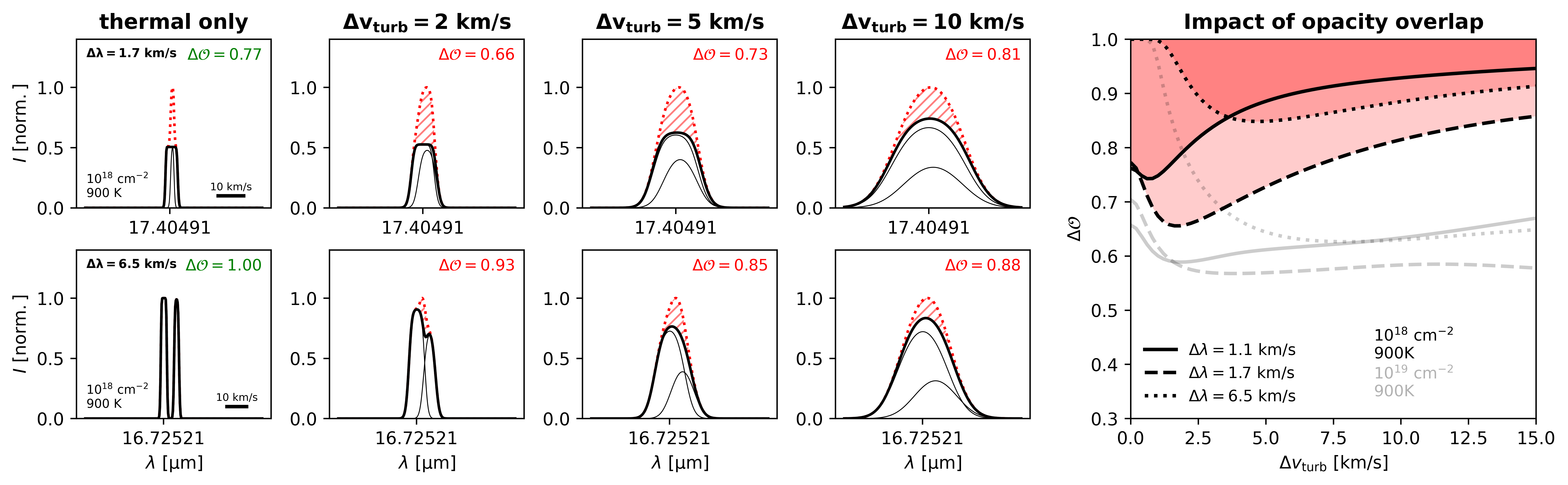}
\caption{Illustration of the effect of local non-thermal line broadening on opacity overlap, demonstrated here for a single parcel of gas with $T=900\mathrm{~K}$ and $N=10^{18}, 10^{19}\mathrm{~cm^{-2}}$ moving in the frame of the disk. \emph{Left panels:} Normalized profiles for \ch{H2O} O-P line pairs with separations of 1.7 (top) and 6.5 km/s (bottom) and $\Delta v_\mathrm{turb}=0$ (i.e. thermal $\Delta v_\mathrm{th}$ only), 2, 5, 10~km/s, where $\Delta v$ is the standard deviation of a Gaussian line profile (see Appendix \ref{app: model_details}). As $\Delta v_\mathrm{turb}$ broadens lines beyond $\Delta v_\mathrm{th}$, the lines increasingly overlap, causing mutual saturation and a decrease in the total flux (thick solid) compared to the sum of the two lines when ignoring the overlap (red dotted), quantified as $\Delta \mathcal{O}=F_{1+2}/(F_1+F_2)$, i.e., the ratio of the integrals under the solid and dotted curves. \emph{Right panel:} $\Delta \mathcal{O}$ is sensitive to $\Delta v_\mathrm{turb}$, $\Delta \lambda$, and the column density. While MIRI cannot resolve the line shapes in the left panels (instrumental and Keplerian broadening are included in Figure \ref{fig: line_grid}), the flux decrease due to opacity overlap in line pairs with separations $\sim 1$--10~km/s is large enough to constrain $\Delta v_\mathrm{turb}$ (see Section~\ref{fig: line_grid} and Figure \ref{fig: line_grid}).}
\label{fig: model_line_grid}
\end{figure*}

Besides the large velocity broadening from disk rotation and blueshifts from outflows, local effects from random motion due to turbulence in the terrestrial planet-forming region ($\lesssim 1$~au) have so far eluded direct observation. A few previous works provided evidence for high turbulence at $\sim 0.1$~au in two young disks from water ro-vibrational lines as observed with IRTF-CSHELL at 2.29~$\mu$m \citep{carr04} and VLT-CRIRES at 2.91--2.98~$\mu$m \citep{salyk22}, covering high-energy lines with $E_u > 8000$~K emitted from a hot inner reservoir ($T \geq 1500$~K). These works used the partial overlap of nearby transitions to break model degeneracies and constrain the local gas velocity (Section \ref{sec: broad_from_overlap}). The Medium Resolution Spectrometer \citep[MRS,][]{jwst-mrs,Argyriou23} in MIRI \citep[][]{miri,miri2} onboard the James Webb Space Telescope \citep[JWST,][]{Gardner23} now covers thousands of water lines at high sensitivity and medium resolution across 5--27~$\mu$m, covering emission across a radially-extended temperature gradient at 0.1--10~au \citep{banz23,banz23b,gasman23,pontoppidan24,romero-mirza24b,banz25,Temmink2025}. We show in this work that the large number and high S/N of overlapping water lines in MIRI spectra now provide the possibility to measure a gas velocity dispersion down to a few km/s ($\approx$~1--10$\%$ of MIRI's resolving power) across this extended inner disk region.

For this first demonstration, we use the MIRI-MRS spectrum from the protoplanetary disk around the T~Tauri star CI~Tau \citep[M${_\star}=0.65~M_{\odot}$, disk inclination = $50^\circ$,][values that we use in this work to estimate Keplerian radii]{manara23,long18} from GO program 1640 (PI: A. Banzatti), as reduced with the JDISCS pipeline (version 9.1) and processed as described in previous works \citep{pontoppidan24,Arulanantham25,banz25}.
Its water spectrum is dominated by hot-warm emission ($> 300$~K) and its excitation has been analyzed in detail across MIRI wavelengths, finding that water lines are globally broadened by Keplerian rotation \citep{banz25}. 
In Section \ref{sec: analysis} we describe the effect of local line broadening and overlap on line opacity and fluxes, our spectral retrieval procedure and its results, and an empirical diagnostic for supra-thermal broadening. In Section \ref{sec: disc} we discuss the multiple implications of this analysis and future prospects for studies of inner disks. 
Throughout this work, the non-thermal portion of the local velocity broadening is interpreted as due to turbulence; other processes are discussed in Section \ref{sec: disc}.

\begin{figure*}
\centering
\includegraphics[width=\textwidth]{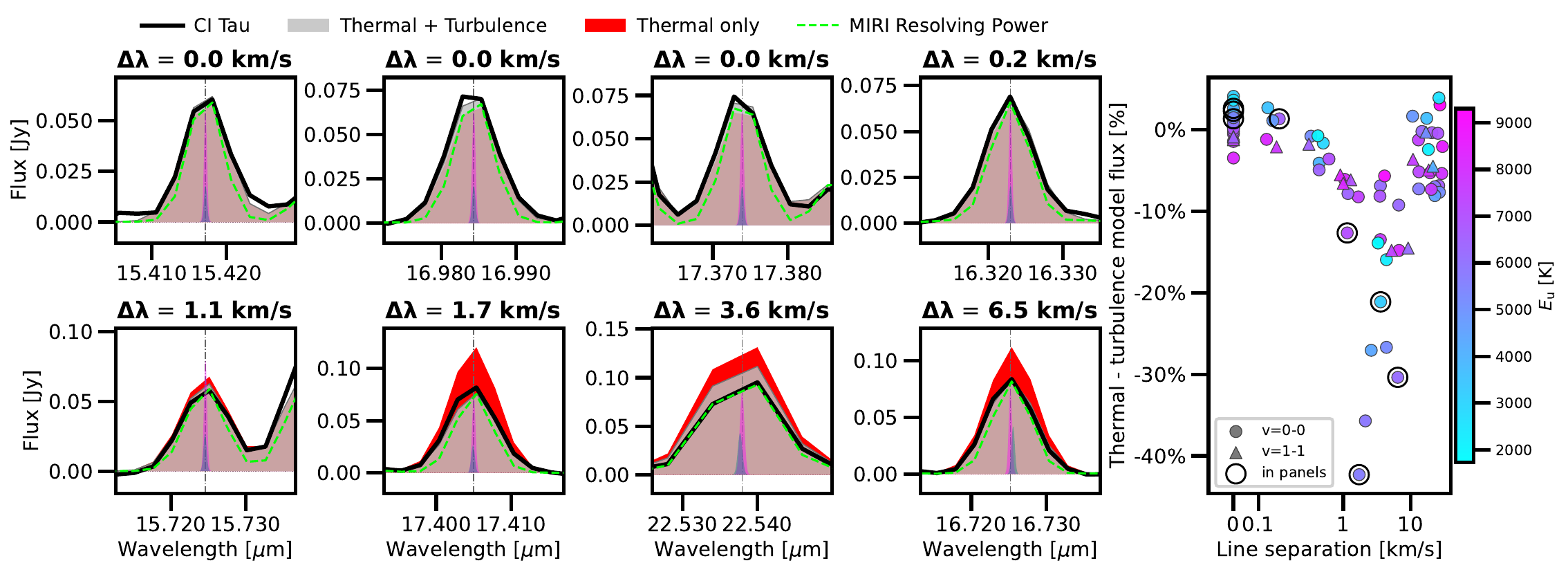}
\caption{Best-fit results from the procedure described in Section \ref{sec: mcmc fit} for the ``turbulent'' and ``thermal'' models. Lower panels show O-P line pairs where transitions are separated by 1--7~km/s (with a Gaussian to show each transition) as an illustration of the overlap effect (Figure \ref{fig: model_line_grid}), in comparison to isolated O-P pairs that fully overlap, which both models fit equally well (upper panels). The two models over the full fitted range are shown in Appendix \ref{app: fit_results}. The green dashed model shows how these lines would be narrower as observed with MIRI's resolving power in the absence of line broadening by Keplerian rotation \citep{banz25}. The panel to the right shows the effect of line opacity overlap over the larger number of line pairs included in the fits.}
\label{fig: line_grid}
\end{figure*}

\section{Analysis \& Results} \label{sec: analysis}

\subsection{Local line broadening from opacity overlap} \label{sec: broad_from_overlap}

Gas emission lines observed from a protoplanetary disk are Doppler broadened on two separate scales: one is due to local random motion or velocity shear along the line of sight (for reference, the sound speed is $\sim 2$~km/s at 1000~K), and one is global, due to Keplerian rotation around the central star and/or winds (producing velocities up to $\sim 100$~km/s in the hot inner region at $\sim 0.1$~au around a solar-mass star). Even with high resolving power, it is hard to distinguish between these two broadening effects from spatially-unresolved hot inner disk gas emission from the velocity-resolved line profiles, due to the dominant Keplerian broadening \citep{najita1996,carr04,salyk22}. However, there is a property that is distinct in the two broadening effects and breaks their degeneracy: line opacity. In Keplerian rotation, photons emitted from the same local gas cell are Doppler-shifted along the line of sight by the same amount and do not interact with molecules in very different radial and azimuthal regions, i.e. the emission from line-of-sights with different Doppler shifts simply adds up in flux in a given transition. Conversely, local motions such as those due to turbulence broaden each transition around its center within the same gas column along the line of sight, causing transitions that are separated by less than the local velocity dispersion to overlap in opacity and contribute to their mutual saturation (Figure \ref{fig: model_line_grid}). 

Since water emission lines observed from disks are typically optically thick \citep[e.g.][]{salyk11_spitz,cn11,banz25}, the net effect from supra-thermal broadening is to decrease the line flux over the overlapping region due to mutual saturation \citep[this was already demonstrated for fully-overlapping water lines in Figure 5 in][]{banz25}. This effect in partly overlapping lines is illustrated in Figure \ref{fig: model_line_grid}, where two line pairs with separations of 1.7~km/s and 6.5~km/s are sequentially broadened first just by their thermal motion (a Gaussian with $\sigma = \Delta v_{th} = \sqrt{k_BT/\mu}$, where $\mu$ is the molar mass, which for water is 18.01 g/mol) and then by an increasingly large additional broadening between 2 and 10~km/s that we attribute to turbulence (with $\Delta v = \sqrt{\Delta v_\mathrm{th}^2 + \Delta v_\mathrm{turb}^2}$; see more discussion in Section \ref{sec: disc}). 
While lines separated by $< 2$~km/s may partly overlap at the temperatures and column densities found in the observed inner disk layers, lines with larger separations overlap and mutually saturate only when supra-thermal broadening is present, reducing the total flux from what would be measured if they did not overlap (right panel in Figure \ref{fig: model_line_grid}). At a given temperature, this flux reduction depends on both the line separation and the column density (Figure \ref{fig: model_line_grid}), enabling us to isolate the local line broadening when multiple lines at different separations are measured even when the line profiles are not fully resolved in velocity, as with MIRI (Figure \ref{fig: line_grid}).

There is an optimal range of line separations that is most sensitive to supra-thermal broadening: not too small, or they may overlap even just with thermal broadening and high optical depth, not too large, or they would not overlap at any physically conceivable broadening.
While a few hundred strong water lines have separations of $\lesssim 10$~km/s from each other across MIRI wavelengths, the most unambiguous way to measure the effect of opacity overlap by non-thermal broadening is from isolated ortho-para (O-P) line pairs that are separated by $> 1$~km/s, since these are not flux contaminated by other lines and each pair shares the same excitation conditions (upper and lower level energy and Einstein-$A$ coefficient), and what sets the transition opacities in each pair at a given temperature and column density are the statistical weights (Appendix \ref{app: model_details}). A list of these lines in the $v=0-0$ band is reported in Appendix \ref{app: line_pairs} for reference, including the two line pairs used in Figure \ref{fig: model_line_grid} for the general illustration of the overlap-saturation effect. 

\begin{figure*}
\centering
\includegraphics[width=1\textwidth]{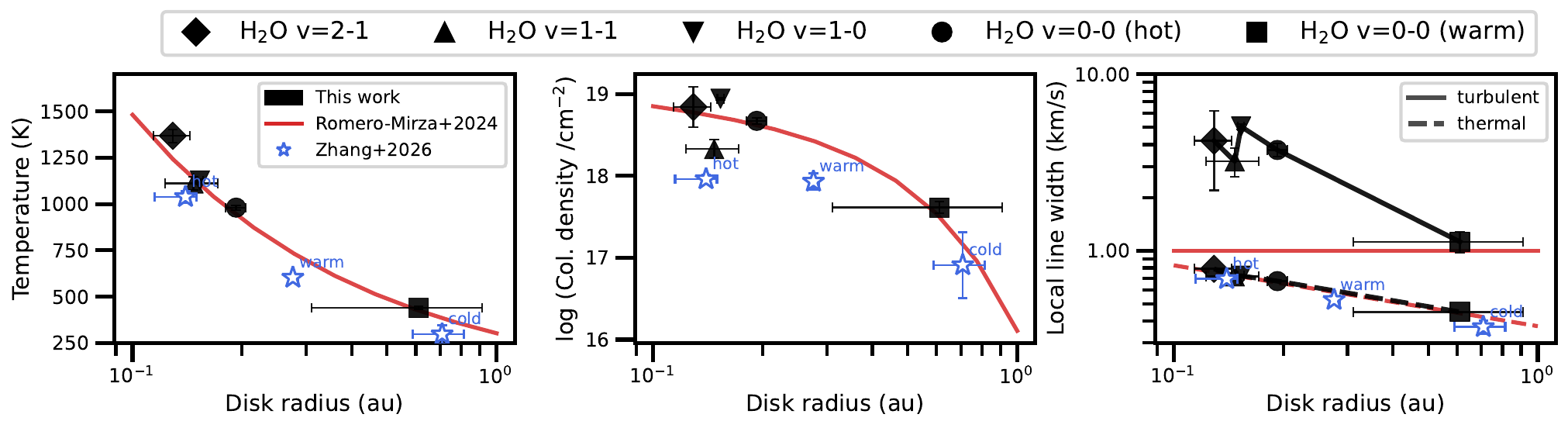}
\includegraphics[width=1\textwidth]{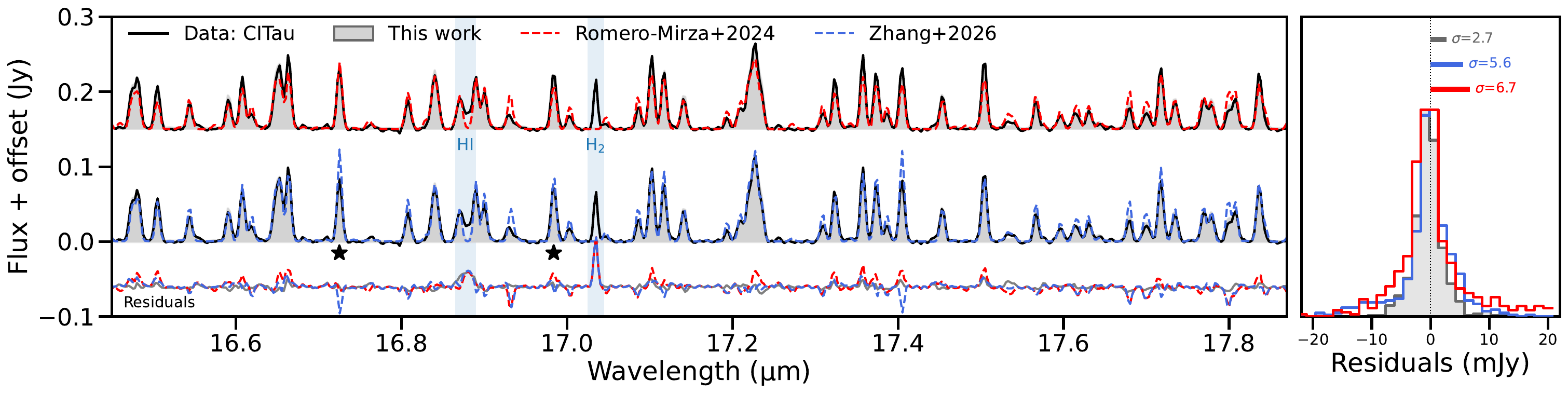}
\caption{\textit{Top:} Radial profiles (black) from our ``turbulent'' fit to CI~Tau as described in Section \ref{sec: mcmc fit}, where the radius on the x-axis is from the resolved Keplerian broadening of line widths (Figure \ref{fig: line_grid}). Previous fits to CI~Tau are included for comparison: the parametric radial profile from \cite{romero-mirza24b} and the 3-component fit from \cite{zhang26}. \textit{Bottom:} the three fits are compared on part of the spectrum; the standard deviation of residuals from our turbulent model is a factor of $\sim2$--10 smaller than residuals from previous models (histogram to the bottom right, considering pixels with \ch{H2O} lines only). Details on the comparison between the different models are reported in Appendix \ref{app: fit_results}. A star marks the two line pairs used for the line-broadening diagnostic ratio in Figure \ref{fig: turb_diagnostic}.}
\label{fig: Radial_profiles}
\end{figure*}

The signal produced by the local velocity broadening in water spectra is therefore strong and unambiguous: while the water temperature and column density gradients can be reproduced very well by a combination of slab components (Section \ref{sec: mcmc fit}), there is a well-defined list of line pairs whose overlapping flux cannot be reproduced unless supra-thermal broadening is accounted for (Figure \ref{fig: line_grid} and Appendix \ref{app: fit_results}). We remark that what sets water apart from other polyatomic molecules observed in MIRI spectra is the density of emitting transitions as a function of wavelength: compared to species like \ch{C2H2}, which previous work showed to saturate by line overlap at high columns \citep[Figure 6 in the extended material in][]{tabone23}, water has a factor of $>$10--50 fewer lines per wavelength (i.e. within one MIRI resolution element at 13--14~$\mu$m, \ch{C2H2} has $\sim$~100--500 emitting transitions in comparison to 1--10 from water). The lower spectral density and wide range in water line opacities observed with MIRI exclude the possibility that the high columns estimated for \ch{C2H2} in \cite{tabone23} are possible for water, or that the MIRI spectra would show many more strong water lines than those that are observed. In the next sections, we describe both the detailed technique developed for a global fit to the spectrum, as well as an empirical diagnostic for local line broadening based on the measured flux ratio of isolated O-P line pairs.

\subsection{Multicomponent slab retrieval} \label{sec: mcmc fit}
We fit the water spectrum from CI~Tau with a multi-slab model that accounts for individual line opacities and their overlap, similar to codes that have been used in multiple works to fit MIRI spectra with three parameters for each slab: an excitation temperature $T$, a column density $N$, and an emitting area $A$ \citep{spectools_ir,iris,tabone23}. The slab model engine used in this work is from iSLAT\footnote{https://github.com/spexod/iSLAT} \citep{banz12,iSLAT} with a new JAX-based \citep{jax2018github} adaptation of \cite{iSLAT_codev5}.
The Keplerian broadening of water lines (FWHM$_\mathrm{rot}$) is directly fitted to the observed line widths, using a Gaussian deconvolved from the measured line broadening with the MIRI resolving power profile as in \cite{banz25}. The local line broadening $\Delta v$ is fitted as a free parameter over the entire spectrum in each slab component. More details on the code and fitting process are provided in Appendix \ref{app: model_details}.

In contrast to previous works, we simultaneously fit all the water bands across MIRI wavelengths and decouple their excitation. This is necessary because their \textit{vibrational} excitation is not in local thermodynamic equilibrium \citep[LTE,][]{bosman22,banz23,banz25}, while the \textit{rotational} excitation is closer to equilibrium and can be reproduced with LTE components \citep{meijerink09,banz12,Vlasblom25}. We include the following individual models: two $v=0-0$ components to approximate the radial gradient \citep{romero-mirza24b,banz25,Temmink2025}, and a single component for each of the $v=1-1$, $v=1-0$, and $v=2-1$ bands. The $v=2-1$ fit results are more uncertain than in the other bands due to how embedded these lines are within the $v=1-0$ lines (see Appendix \ref{app: fit_results}).

We perform two fits: one with free $\Delta v_{\mathrm{fit}}$ (we call this the ``turbulent'' model, by attributing any supra-thermal broadening to turbulence), which we deconvolve into its thermal $\Delta v_{\mathrm{th}}$ and non-thermal $\Delta v_{turb}$ portions as noted in the previous section, and one, for reference, where we fix $\Delta v_{fit}$ to thermal broadening only (based on each slab's $T$, we call this the ``thermal'' model).
Our best-fit results for CI~Tau are shown in Figures \ref{fig: line_grid}, \ref{fig: Radial_profiles} and Appendix \ref{app: fit_results}. A supra-thermal broadening is found in all slab components, decreasing with the Keplerian disk radius (from the resolved line widths) from $\Delta v_{\mathrm{turb}} \sim 5$~km/s at $R_{\rm{kepl}} \sim 0.1$~au down to $\Delta v_{\mathrm{turb}} \sim 1$~km/s at $R_{\rm{kepl}} \sim 0.6$~au (corresponding to 2--7 times the thermal broadening of the individual slab components). For reference to our results, both the dust sublimation radius and the inner CO-emitting radius are found near $\sim$~0.1--0.2~au in CI~Tau \citep{eisner07,Soulain2023,banz22}, overlapping with the Keplerian radii we find for the hot water reservoir.
The turbulent model is clearly favored over the thermal model as well as over previous fits to CI~Tau that did not de-couple the excitation of water bands nor fit the Keplerian broadening and local broadening \citep{romero-mirza24b,zhang26}, as shown in Figure \ref{fig: Radial_profiles} and Appendix \ref{app: fit_results}.

\subsection{Empirical diagnostic for supra-thermal broadening}
\begin{figure}
\centering
\includegraphics[width=0.45\textwidth]{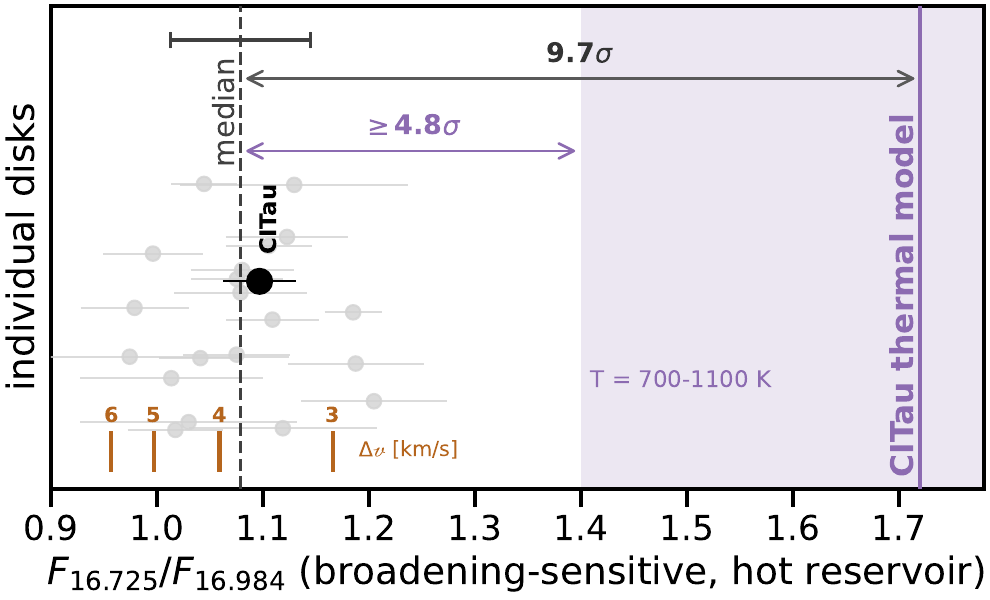}
\caption{Distribution of flux ratio values for the local-broadening diagnostic defined in the text (using isolated O-P line pairs with $E_u \sim 6000$~K). The grey datapoints show measurements in the JDISCS-Cycle1 sample from \cite{banz25}; their median value is consistent with CI~Tau and $\sim9 \sigma$ away from its thermal model (Figure \ref{fig: line_grid}). The shaded region shows values from slab models spanning properties found for the hot reservoir in \cite{zhang26} and this work ($T = 700$--1100~K and $N = 5 \times 10^{17}$-- 5 $\times 10^{18}$~cm$^{-2}$). Values at different $\Delta v$ for a model with $T = $ 950~K and $N = 1 \times 10^{18}$~cm$^{-2}$ are shown at the bottom for reference.}
\label{fig: turb_diagnostic}
\end{figure}

In addition to the detailed fit of CI~Tau, we present a new empirical diagnostic line ratio that is sensitive to the local line broadening, expanding on previous $T$, $N$, and non-LTE diagnostics presented in \cite{banz25}. We use iSLAT to explore all the exactly overlapping O-P line pairs that are not blended with other transitions from any other species detected in MIRI spectra and that are as close as possible in properties to the partly-separated line pairs provided in Appendix \ref{app: line_pairs}. We identify as the best diagnostic for non-thermal broadening in the hot water reservoir the ratio of the partly-separated 16.725~$\mu$m pair and the exactly overlapping line pair at 16.984~$\mu$m (both pairs included in Figure \ref{fig: line_grid} and Table \ref{tab: line list}, with $E_u \sim 6000$~K). Given their similar $E_u$ and $A_{ul}$, these line pairs are similarly sensitive to $T$ and $N$ and their ratio is mostly sensitive to the flux reduction produced by line overlap (Section \ref{sec: broad_from_overlap}) rather than to other excitation effects, including non-LTE that sub-populates lines according to their $E_u$ and $A_{ul}$ \citep{meijerink09}. As shown in Figure \ref{fig: turb_diagnostic}, any pure-thermal-broadened model for the hot component has a ratio of $> 1.4$ (a value that increases up to $\sim1.8$ with $N = 10^{19}$~cm$^{-2}$), while CI~Tau has a ratio of $1.1$. By measuring this ratio in the sample of JDISCS targets from \cite{banz25} we find similar values, with a median consistent with CI~Tau and $\geq 5 \sigma$ away from the pure-thermal model values. This empirical diagnostic suggests that CI~Tau has a supra-thermal velocity broadening in the hot water reservoir that is representative of other disks with similar stellar mass and accretion rate; the full spectral fits of the larger sample will be presented in future work.

\section{Discussion} \label{sec: disc}
In this work, we find evidence for supra-thermal local line broadening ($\sim4$--5~km/s, or 5-7 times the pure thermal broadening) in the hot inner water reservoir of CI~Tau (1000--1400~K at 0.1--0.2~au), decreasing to $\sim1$~km/s at $T\sim 440$~K and $\sim 0.6$~au (2 times thermal).
Previous fits to MIRI spectra have either assumed pure thermal velocity \citep[e.g.][which is $\Delta v < 1$~km/s for the typical temperatures found in inner disks, see Table \ref{tab: results}]{zhang26}, or added in quadrature a small turbulent component of 1~km/s \citep[e.g.][]{romero-mirza24b}, or fixed $\Delta v$ to 2~km/s to account for some turbulence \citep[e.g.][]{salyk11_spitz,grant23,tabone23}. By finding some improvement in water fits when using a larger $\Delta v$ value, \cite{Temmink2025} argued that inner disks could be more turbulent than assumed in previous slab fits, as now supported in this work. A turbulence velocity of $\approx 10$~km/s was also proposed in two disks before JWST \citep{carr04,salyk22}, from fits to high-energy ro-vibrational lines with $E_u > 8000$~K (see Section \ref{sec: intro}).

A supra-thermal gas velocity broadening could in principle be due to different processes or their combination: local random motion, a velocity shear along the line-of-sight, and pressure broadening. The latter, relevant in planetary atmospheres and detected in the disk midplane from the millimeter CO lines \citep{Yoshida22}, is unlikely at the densities in the inner disk surface emitting layers. Typical examples where line radiative transfer is dominated by velocity shear are interstellar shocks and expanding envelopes. Even in Keplerian disks, a line-of-sight can cross multiple disk layers of different projected velocity, creating a local velocity shear \citep{horne_marsh1986}. However, this shear is smaller than the sound speed when the emission comes from a geometrically thin upper layer, as indicated by thermochemical models for infrared water emission \citep[e.g.][]{woitke18,bosman22}. 

Alternatively, a supra-thermal velocity shear could be produced by transonic accretion at the disk surface or disk winds, both found in numerical simulations of magnetized inner disks \citep{Jacquemin-Ide21}. A wind origin would require water to survive the strong irradiation of the gas as it is lifted above the disk atmosphere and might provide part or all the supra-thermal broadening possibly even without requiring turbulence, a scenario that needs to be further tested \citep[e.g.][]{yvart16,wang19}. 

The contribution from a velocity shear in the Keplerian disk and/or the vertical velocity structure in a sub-Keplerian wind should be tested with 3D line radiative transfer in future work. In the rest of this discussion, we focus on the better-documented turbulence interpretation for supra-thermal velocity broadening, which has multiple implications for fundamental aspects of our knowledge of planet-forming regions. 

\newpage

\subsection{Implications for $\alpha$ viscosity and accretion}

It is an open question whether the magneto-rotational instability (MRI), the favorite candidate to drive turbulence, operates across the whole disk, since it requires sufficient coupling between the magnetic field and the gas \citep[][]{balbus98,lesur24}.
While at $\gg 10$~au in the outer disk ALMA studies have reported upper limits on the turbulent Mach number $\Delta v_{turb}/c_s \lesssim 0.1$ \citep[$\alpha \lesssim 10^{-2}$,][for a review]{Rosotti2023}, the few successful detections \citep{flaherty2020,flaherty2024,pancarr2024,hardiman2026,sai2026} have yielded at most Mach $\sim0.5$.  
On the contrary, if the supra-thermal line broadening found in this work is due to random motion, the inner disk surface in CI~Tau at $<1$ au should be highly turbulent, with velocity fluctuations larger than the sound speed (Mach $\sim2$--2.5), i.e. $\alpha \gtrsim 1$. 

The water emission observed with MIRI extends over two important regions identified by theoretical studies (see, e.g., Figure 6 of \citealt{lesur24}): an inner region expected to be MRI-active due to thermal ionization and the so-called ``dead zone'', where the gas is poorly ionized, and turbulence is low. Our results show temperatures $> 1000$~K at $< 0.2$~au, inside the active region \citep{DeschTurner2015}. Water emission comes from a surface layer at z/R~$\sim 0.2$ \citep[e.g.][]{Woitke24, Vlasblom25}; while most MRI simulations find subsonic turbulence close to the disk midplane, transonic values have been found in the disk corona at radii larger than 1 au in a few 3D magneto-hydrodynamics simulations \citep[e.g.,][]{flock2011,flock2013,simon2015}, including super-sonic turbulence at $< 1$~au when vertical magnetic fields are included \citep[Figure 5 in][]{flock2017}. The transition to the dead zone is expected within 0.5--1~au, but its exact radius depends on the detailed microphysics, e.g. \citet{Jankovic}. While our results show turbulence decreasing with radius, it is still transonic (Mach $\sim$ 1) at $\sim 1$ au, implying that the warm water reservoir is not in the dead zone. An explanation could be that the surface disk layer is still turbulent due to stellar X-ray or cosmic ray ionization or other hydro-instabilities \citep{gammie96,lesur24}. 

If we are indeed measuring turbulence in the water-emitting inner disk layer, we can use our result to estimate the accretion rate carried by the visible surface layer as \citep[e.g.][]{pringle1981}:
\begin{equation}
\begin{split}
    \dot{M}= & 6.8\times10^{-10}
\, \alpha \, \left(\frac{T}{1000\,{\rm K}}\right) \left(\frac{N_{\mathrm{H_2O}}}
{5\times10^{18}\,{\rm cm}^{-2}}\right)
\left(\frac{10^{-4}}{x_{\mathrm{H_2O}}}\right) \\
& \left(\frac{R}{0.2\,{\rm au}}\right)^{3/2}
\left(\frac{M_\star}{0.65\,M_\odot}\right)^{-1/2}
\,M_\odot\,{\rm yr}^{-1},
\end{split}
\end{equation}

where we have assumed steady state and typical values from our slab model fits, with $x_{\mathrm{H_2O}}$ being the water abundance. This implies that even with the high inferred turbulence levels, the visible water column is carrying only a small fraction of the observed CI Tau accretion rate (which is $\approx 10^{-8} \,M_\odot\,{\rm yr}^{-1}$, \citealt{donati20}). If accretion is driven by viscosity, turbulence should therefore extend to the layer below the infrared-emitting surface that is visible with MIRI.

\subsection{Implications for inner disk chemistry}
Water gradients in temperature and column density as a function of disk radius provide an important benchmark for thermo-chemical models \cite[e.g.][]{Calahan26,Tabone24,esteve26,Arabhavi26,Woitke24,Kanwar2024,Vlasblom25,Frediani_prodimogrid_2026}, which need detailed validation on the observed MIRI spectra to become predictive for chemical gradients in the planet-forming region in the midplane.
Since column density and $\Delta v$ have some degeneracy in slab fits \citep[e.g.][]{tabone23}, the supra-thermal line broadening found in this work implies that previously published slab fit results currently underestimate the slab column density by factors of at least 2--5 depending on the assumption they made on $\Delta v$ \citep[see the comparison of our turbulence and thermal fits, and][]{Temmink2025}. However, the observed gas mass is less sensitive to that, due to the area compensating for the different column density when a large range in line opacities is included in the fit, as is the case for water \cite[Table \ref{tab: results} and e.g.][]{romero-mirza24b,Arulanantham25,zhang26}. 
In addition to improving column density estimates, the lower residuals in water-subtracted spectra (Figure \ref{fig: Radial_profiles}) will also support a better analysis of other molecules and rarer species that are embedded into the water forest \citep[e.g.][]{grant23,Salyk26,Colmenares24}, improving current estimates of C/O ratios in inner disks. 

The presence of strong turbulence could imply that the molecular abundances in the infrared-emitting disk surface are linked to those of the midplane, with important implications for using JWST to study the formation history of planetary atmospheres. It would also imply that the molecular abundances are affected by gas mixing that can bring reactive radicals to the midplane and inject potentially complex species in the top layers \citep[e.g.][]{woitke22}. Therefore, state-of-the-art thermochemical models that aim at constraining elemental abundances in inner disks \citep[e.g.][]{esteve26,Arabhavi26} may need to take vertical mixing into account (see also Section \ref{sec: disc water enrich}). A larger local broadening may also imply that cooling by optically thick lines will be more efficient, because photons will escape more easily; this will impact the thermal gas structure in the upper disk layers.

\subsection{Implications for inner water enrichment} \label{sec: disc water enrich}
Transport processes (advection, turbulent diffusion, and settling and radial drift of icy solids) can significantly alter the inner disk water distribution and column density profile \citep{cuzzi2004,cieslacuzzi06, meijerink09, krijt_2016,houge_2025, wang2025} and numerical simulations that include chemical networks as well as transport in 1D \citep{Furuya2013,woitke18}, 1+1D \citep{Vlasblom26}, or 2D \citep{Kaeufer26b} highlight the sensitivity of the outcome to the assumed viscosity and associated mixing timescales. Generally, higher (but spatially constant) turbulence levels result in more efficient vertical mixing and an `upwelling' of midplane water to the surface layers, with or without pebble drift (e.g., Figure~11 in \citealt{Furuya2013} and Figure~7 in \citealt{Kaeufer26b}), while strong vertical gradients in diffusivity can alter this picture by influencing motions and residence times of grains \citep{ciesla2011} and promoting ice sequestration in the midplane \citep{xu2017}. Measuring gas turbulence in the disk surface layer would bring us one step closer to a comprehensive picture of dust and volatile co-evolution in the inner disk, which requires accounting for mixing from MRI but also other hydro instabilities like the Vertical Shear Instability \citep[VSI, see][]{lesur24,Bosman2023}.

\subsection{Implications for planet formation}
In planet formation, as outlined in the modern core accretion paradigm \citep[e.g.,][]{drazkowska2023}, turbulence plays a critical role at essentially every stage, influencing: dust coagulation, settling, drift and trapping \citep{birnstiel2024}; planetesimal formation \citep{Klahr2020}; pebble accretion \citep{Johansen2017}; and gas-driven migration, gap opening, and planet-disk interactions more generally \citep{Paardekooper2023}. As a result, studies attempting to tie final planet properties (e.g., masses, orbits, compositions) to formation scenarios and disk properties are hindered by uncertainties of what realistic (inner disk) turbulence levels are and how they evolve \citep[e.g.,][]{Booth2017, Schneider2021b, Astrakhantsev2026}. A high turbulence velocity, if present down to the midplane, would result in smaller maximum grain sizes and less settling \citep{KrijtCiesla2016}, slower (but more prolonged) pebble drift \citep{Drazkowska2021}, leakier gaps \citep{Houge2026}, inefficient planetesimal formation through the streaming instability \citep{Li2021}, and slower pebble accretion \citep{Ormel2018} -- generally frustrating many of the earlier planet formation stages.

\section{Summary \& Conclusions} \label{sec: concl}
In this work, we have demonstrated that the unprecedented combination of spectral coverage, sensitivity, and resolving power of JWST-MIRI now enables us to isolate the distinct flux reduction from mutual saturation of O-P water lines that partly overlap on their wings, requiring a supra-thermal broadening from the local velocity dispersion. This broadening implies Mach velocities of 2--2.5 in a hot inner surface layer at $\sim0.1$--0.5~au in the disk of CI~Tau, which, if due to turbulence, would be consistent with an MRI-active zone in the disk surface layer. An empirical line ratio diagnostic sensitive to local broadening shows similar values in several other disks, suggesting that supra-thermal broadening in this inner layer may be common in planet-forming T~Tauri disks. This result has fundamental implications for multiple aspects of our understanding of disk evolution and planet formation, which can now be tested against spectra observed with MIRI. Future work should also investigate this local broadening effect with 2D/3D radiative transfer models, non-LTE excitation, and the thermo-chemical velocity structure of inner disks and winds to test the relative contributions of different gas layers and improve our understanding of the physical conditions in the inner disk surface.

\acknowledgments
This work includes observations made with the NASA/ESA/CSA James Webb Space Telescope. The JWST data used in this paper can be found in MAST: \dataset[10.17909/awk6-2r26]{http://dx.doi.org/10.17909/awk6-2r26}. The data were obtained from the Mikulski Archive for Space Telescopes at the Space Telescope Science Institute, which is operated by the Association of Universities for Research in Astronomy, Inc., under NASA contract NAS 5-03127 for JWST. The observations are associated with JWST GO Cycle 1 programs 1549, 1584, and 1640.
A part of this research was carried out at the Jet Propulsion Laboratory, California Institute of Technology, under a contract with the National Aeronautics and Space Administration (80NM0018D0004).
The authors are grateful to Ilaria Pascucci and Mario Flock for helpful conversations on this work, and to two referees for constructive feedback that improved this work. 
T.K. was supported by Science and Technology facilities Council (STFC) grant no. ST/Y002415/1. S.K. was partly supported by Science and Technology facilities Council (STFC) grant no. ST/Y002415/1.
A.B. wishes to dedicate this work to Aldo and Teresa Brandirali on the occasion of his 85th birthday and in light of the difficult illness they face, in grateful recognition of their entire life spent to serve the people.

\facilities{JWST}

\software{
Matplotlib \citep{matplotlib}, NumPy \citep{numpy}, SciPy \citep{scipy}, Seaborn \citep{seaborn}, Astropy \citep{astropy:2013, astropy:2018, astropy:2022}, LMFIT \citep{lmfit}, iSLAT \citep{iSLAT,iSLAT_codev5}, emcee \citep{emcee}, JAX \citep{jax2018github}, spectres \citep{carnall2017spectres:-ee7}.
}

\appendix

\section{Line pairs sensitive to local line broadening} \label{app: line_pairs}
Table \ref{tab: line list} reports isolated O-P line pairs that are sensitive to local line broadening as described in Section \ref{sec: analysis}, together with the line fluxes measured in the data and produced by the model fits (Section \ref{sec: analysis}).

\begin{deluxetable}{l l c c || c c c }
\tabletypesize{\small}
\tablewidth{0pt}
\tablecaption{\label{tab: line list} Isolated \ch{H2O} $v=0-0$ ortho-para pairs that are sensitive to non-thermal broadening.}
\tablehead{Wavelength & Transitions (upper-lower) & $A_{ul}$ & $E_{u}$ & $F_{\rm{turb}}$ & $F_{\rm{obs}}$ & $F_{\rm{th}}$\\
($\mu$m) & (format: $v_1 v_2 v_3~~J_{\:K_a \:K_c}$) & (s$^{-1}$) & (K) & \multicolumn{3}{c}{($10^{-15}$ erg ~s$^{-1}$ ~cm$^{-2}$)}}
\tablecolumns{7}
\startdata
\multicolumn{2}{l}{\textbf{Transitions separation: 1.1 km/s}} & & \\
15.72463 & 000-000 \: $16_{\:11\:6} - 15_{\:10\:5}$ & 87.1 & 7078  & \multirow{2}{*}{5.77} & \multirow{2}{*}{5.35(0.11)} & \multirow{2}{*}{6.26}\\
15.72457 & 000-000 \: $16_{\:11\:5} - 15_{\:10\:6}$ & 87.1 & 7078 & \\
\hline
\multicolumn{2}{l}{\textbf{Transitions separation: 1.7 km/s}} & & \\
17.40501 & 000-000 \: $14_{\:10\:5} - 13_{\:9\:4}$ & 65.9 & 5643  & \multirow{2}{*}{6.06} & \multirow{2}{*}{6.54(0.15)} & \multirow{2}{*}{9.66} \\
17.40491 & 000-000 \: $14_{\:10\:4} - 13_{\:9\:5}$ & 65.9 & 5643 & \\
\hline
\multicolumn{2}{l}{\textbf{Transitions separation: 3.6 km/s}} & & \\
22.53769 & 000-000 \: $10_{\:8\:2} - 9_{\:7\:3}$ & 33.2 & 3243 & \multirow{2}{*}{8.98} & \multirow{2}{*}{7.06(0.20)} & \multirow{2}{*}{10.7}\\
22.53796 & 000-000 \: $10_{\:8\:3} - 9_{\:7\:2}$ & 33.2 & 3243 & \\
\hline
\multicolumn{2}{l}{\textbf{Transitions separation: 6.5 km/s}} & & \\
16.72522 & 000-000 \: $15_{\:10\:5} - 14_{\:9\:6}$ & 68.6 & 6163  & \multirow{2}{*}{7.08} & \multirow{2}{*}{6.91(0.11)} & \multirow{2}{*}{9.75}\\
16.72558 & 000-000 \: $15_{\:10\:6} - 14_{\:9\:5}$ & 68.6 & 6163 \\
\multicolumn{3}{l}{\textit{Reference pair for broadening diagnostic (Fig. \ref{fig: turb_diagnostic}):}} & & \\
16.98433 & 000-000 \: $14_{\:11\:4} - 13_{\:10\:3}$ & 80.7 & 6003  & \multirow{2}{*}{6.23} & \multirow{2}{*}{6.57(0.13)} & \multirow{2}{*}{5.79}\\
16.98433 & 000-000 \: $14_{\:11\:3} - 13_{\:10\:4}$ & 80.7 & 6003 & \\
\hline
\multicolumn{2}{l}{\textbf{Transitions separation: 10.7 km/s}} & & \\
18.71709 & 000-000 \: $13_{\:9\:4} - 12_{\:8\:5}$ & 50.1 & 4817  & \multirow{2}{*}{9.99} & \multirow{2}{*}{7.22(0.41)} & \multirow{2}{*}{9.42}\\
18.71776 & 000-000 \: $13_{\:9\:5} - 12_{\:8\:4}$ & 50.1 & 4817 & \\
\hline
\multicolumn{2}{l}{\textbf{Transitions separation: 26.4 km/s}} & & \\
25.06413 & 000-000 \: $9_{\:7\:2} - 8_{\:6\:3}$ & 22.7 & 2605  & \multirow{2}{*}{10.5} & \multirow{2}{*}{8.35(0.87)} & \multirow{2}{*}{9.61}\\
25.06634 & 000-000 \: $9_{\:7\:3} - 8_{\:6\:2}$ & 22.7 & 2605 & \\
\hline
\enddata
\tablecomments{Line properties are from HITRAN 2024 \citep{hitran24}. Columns to the right of the vertical separator are specifically from our fits to the CI~Tau spectrum, listing the integrated line flux from the turbulent model $F_{\rm{turb}}$, the observed line flux $F_{\rm{obs}}$ (with its 1-$\sigma$ error in parentheses), and the flux from the pure thermal model $F_{\rm{th}}$ for reference. The line center optical depth for the individual transitions in the turbulent model spans the range 2--190 in the hot component and 0.4--25 in the warm component (where this component contributes at least 10\% of the line flux; where it contributes less flux, its transitions all have opacity $<0.1$).}
\end{deluxetable}

\section{Slab Radiative Transfer and MCMC fit implementation}
\label{app: model_details}

As in similar previous works modeling MIRI spectra, we model each molecular component as a single slab in LTE, adopting molecular data and the partition function from HITRAN. To use the most complete and accurate line list for water, we use the new HITRAN 2024 release \citep{hitran24} complemented with the HITEMP 2010 line list \citep{HITEMP10}, which includes high-energy lines detected across MIRI wavelengths \citep[$E_u > 10,000$~K,][]{banz25,Salyk26}. 
As in previous works, the model assumes a local Gaussian profile with standard deviation $\Delta v = \Delta V/(2\sqrt{2\ln2})$ where $\Delta V$ is the FWHM, which is a free parameter in our ``turbulent'' fit (Section \ref{sec: analysis}). The line radiative transfer problem for a homogeneous slab of gas is solved in LTE and accounting for absorption and emission of the molecular species considered \citep{banz12,slabspec,tabone23}; the implementation was previously presented in the Appendix of \citet{banz12}, and in this work we include absorption from overlapping lines as described in the following. The radiative transfer equation for the line intensity $I$ is 

\begin{equation}
 I = B_\nu(T)\, \frac{\nu~\Delta V}{c~2\sqrt{\ln 2}}\, \int_{-\infty}^{\infty} \left[ 1 - \exp\!\left( -\tau_0\, e^{-x^2} \right) \right] dx ,
\label{eq: emerg flux}
\end{equation}

where $B_\nu(T)$ is the Planck function, $\nu$ the line frequency, and the line center optical depth $\tau_0$ is given by 

\begin{equation}
 \tau_0 = \frac{c^3}{8\pi\nu^3}\, g_u A_{ul}\, \frac{N}{Q(T)} \left[ e^{-E_l/kT} - e^{-E_u/kT} \right] \frac{2\sqrt{\ln 2/\pi}}{\Delta V},
\label{eq: line center o.d.}
\end{equation}

with $A_{ul}$ the Einstein-A coefficient, $g$ the statistical weights for upper $u$ and lower $l$ levels, and $Q(T)$ the partition function.
The integral in Equation~\ref{eq: emerg flux} is evaluated in the dimensionless velocity offset $x = 2\sqrt{\ln 2}\, v/\Delta V$, i.e.\ $v$ normalized by the Gaussian $1/e$ half-width $\Delta V/(2\sqrt{\ln 2})$, using a fixed 20-point Gauss-Legendre rule with nodes $x_k \in [-6, 6]$ and weights $w_k$ at each node. The observed spectral flux density is then obtained by multiplying by the solid angle $A/d^2$, where $A$ is the projected emitting area of the slab and $d$ is the distance to the object, and convolving to MIRI's resolving power \citep{pontoppidan24,banz25}. We then resample the model to the pixel sampling of the observed MIRI spectrum using an adaptation of the \texttt{spectres} Python package \citep{carnall2017spectres:-ee7}.

Lines whose opacity profiles overlap cannot be treated independently \citep{tabone23,banz25}. Each line $i$ is therefore integrated on its own set of nodes, centered on its rest frequency $\nu_i$, and the opacity of every neighboring line $j$ within $|d_{ij}| \le 7$ is added at each node. Here $d_{ij} = 2\sqrt{\ln 2}\, v_{ij}/\Delta V$, and $v_{ij} = c\,(\nu_j - \nu_i)/\nu_i$ is the velocity separation of the two lines. The total opacity seen by line $i$ is

\begin{equation}
  \tau_{{\rm tot},i}(x) = \sum_j \tau_j \exp\!\left[ -(x - d_{ij})^2 \right],
  \label{eq: overlap sum}
\end{equation}

where the sum includes line $i$ itself ($d_{ii} = 0$) and $\tau_j$ is the line-center optical depth of line $j$. The emitted fraction $1 - e^{-\tau_{{\rm tot},i}(x_k)}$ at each node is divided among the overlapping lines in proportion to their local opacity, $\tau_i e^{-x_k^2}/\tau_{{\rm tot},i}(x_k)$. The integral in Equation~\ref{eq: emerg flux} for line $i$ then becomes

\begin{equation}
  \sum_{k=1}^{20} w_k \, \tau_i e^{-x_k^2} \,
  \frac{1 - e^{-\tau_{{\rm tot},i}(x_k)}}{\tau_{{\rm tot},i}(x_k)}.
  \label{eq: blended cog}
\end{equation}

Because the opacity shares of all lines sum to unity at every frequency, the summed emission of overlapping lines equals that of their combined opacity, $\int \left[ 1 - e^{-\tau_{\rm tot}(x)} \right] dx$, to the accuracy of the quadrature. For an isolated line, Equation~\ref{eq: blended cog} reduces to the quadrature of Equation~\ref{eq: emerg flux}, and in the optically thin limit to $\sqrt{\pi}\,\tau_i$, independent of blending. Neighbors beyond $|d_{ij}| = 7$ change the flux of a line by less than $2\times10^{-4}$ for line-center optical depths up to $10^4$. 
We have benchmarked our code output to that of \cite{spectools_ir}, which also includes line opacity overlap, and we get the same spectrum to better than a few $\%$, including over lines that are fully and partly overlapping in opacity up to the supra-thermal velocities found in this work.

MCMC sampling is performed using the Python package \texttt{emcee} \cite{emcee}. 
Uniform priors were adopted to appropriately bracket each temperature component as in previous works \citep[e.g.][]{zhang26}, with the addition of $0.01 \leq \Delta V \leq 20.0$ km/s, and $0.0 \leq \text{FWHM}_{rot} \leq 170.0$ km/s. We exclude the regions of CO at 4.9--5.35~$\mu$m and that of organics at 12--15~$\mu$m due to their significant contamination of water emission; we also exclude all the pixels where atomic lines are detected \citep[see][for the case of CI~Tau]{banz25}. In addition to water, in the long wavelength range we fit one component of OH just to account for it in the data, since it overlaps with several water lines. We find similar results to previous works but do not report them here for brevity.
For each pixel, $i$, we evaluate the log probability as:

\begin{equation}
    \ln \mathcal{L} = -\frac{1}{2}\sum_i \left[ \frac{(F_{obs}-F_{model})^2}{\sigma_{i}^2 + s^2}+ \ln \left( 2\pi \left( \sigma_{i}^2 + s^2  \right) \right)\right],
\end{equation}
where $\sigma_{i}$ is the pixel flux error and $s$ is a single global "jitter" parameter (in Jy) that is added in quadrature to pixel errors \citep[similar to, e.g.][]{czekala2015,fulton2018radvel:-c00}, with a uniform prior of $0.0 \leq s \leq 1.0$. 

To sample the parameter space well, we use Sobol sampling to generate 1000 initial parameter guesses. We then use these initial guesses as starting points for a Maximum A Posteriori (MAP) pre-fitting routine. We use SciPy's minimize function~\citep{scipy} with the L-BFGS-B method on 1000 starting locations to minimize $\ln \mathcal{L}$. We then initialize walkers from the parameters of the best-fit MAP.
For walker move proposals, we use a combination of DE (\%80) and DESnookerMove (\%20) (e.g.~\citealt{braak2008}). We sample the parameter space using a number of walkers corresponding to 20 times the number of free parameters (e.g.~\citealt{Temmink2025}). For the turbulent fit, we use 6 molecular components, each with 5 free parameters, for a total of 30 free parameters. For the thermal fit, with $\Delta v$ fixed by each slab temperature, the total is 24. The jitter term described above adds one additional free parameter in each model. We allowed the chain to explore the parameter space for up to 300,000 iterations.

\section{Fit results} \label{app: fit_results}
Table \ref{tab: results} reports results for our ``turbulent'' and ``thermal'' model fits. Without the jitter term, the reduced $\chi_r^2$ is 12.8 for the turbulent model against 18.7 for the thermal one; even after rescaling the uncertainties so that $\chi_r^2$ of the turbulent model is unity, the Bayesian Information Criterion (BIC) gives $\Delta$BIC $> 100$ in the thermal model compared to the turbulent model, far above the conventional threshold of 10 \citep{Kass1995}, indicating the data strongly favor the turbulent model. Figure \ref{fig: CITau_fullspec1} shows the best-fit models where they are fitted over the observed MIRI spectrum of CI~Tau.

Comparison with previous fits to the MIRI spectrum of CI~Tau shows that the new approach implemented in this work retrieves a similar temperature radial profile (where temperature is very well constrained by the large number of water transitions), but for the first time accounting for the excitation of all water bands and anchored to the resolved Keplerian line widths from $\sim0.1$~au out to about 1 au (Figure \ref{fig: Radial_profiles}). The tapered power law fit by \citet{romero-mirza24b} assumed a constant turbulent velocity of 1~km/s and fitted the $v=0-0$ and $v=1-1$ lines together, causing the overestimation of the $v=1-1$ fluxes. The 3-component fit by \citet{zhang26} also fitted a similar range and overestimated the $v=1-1$ fluxes but assumed only thermal broadening. In CI~Tau, a colder ($T < 300$~K) component provides only a minor flux contribution to a few lines at 22--27~$\mu$m \citep{banz25,zhang26}, so we do not include it in our fits in this work.
We compare all models over the region they fit in common, 15-26.5~$\mu$m, by using the spectrum fitted in this work: the $\chi_r^2$ is, respectively, 45 and 32 for \citet{romero-mirza24b} with 6 parameters and \citet{zhang26} with 9 and the $\Delta$BIC of both models compared to our turbulent model is $> 100$. The standard deviation of residuals $\sigma_r$ over the highest-S/N region is higher than in our fit by a factor of $\sim2$ (Figure \ref{fig: Radial_profiles}), reaching extremes of up to 13 times our $\sigma_r$ in correspondence with the water line peaks, especially in the $v=1-1$ and in the partly overlapping lines (Table \ref{tab: line list}). Neither of the previous fits included Keplerian line broadening from disk rotation, and the disk radii in \citet{zhang26} are simply from the equivalent slab area as $R_{eq} = \sqrt{A_{slab}/\pi}$ (which we plot as half-radii values in Figure \ref{fig: Radial_profiles} to indicate the approximate center of each slab). The lower column density estimated in the fit by \citet{zhang26} is due to assuming thermal broadening (since $\Delta v$ and $N$ have some degeneracy), just as we find between our turbulent and thermal fit results (Table \ref{tab: results}).

\begin{deluxetable*}{l l c c c c c c c c c}
\tablewidth{0pt}
\tablecaption{\label{tab: results} Fit results for CI~Tau following the procedure explained in Section \ref{sec: analysis}.}
\tablehead{\colhead{Band} & \colhead{Comp.} & \colhead{T} & \colhead{N} & \colhead{A} & \colhead{M} & \colhead{FWHM$_{rot}$} & \colhead{R$_{kepl}$} & \colhead{$\Delta v_{fit}$} & \colhead{$\Delta v_{th}$} & \colhead{$\Delta v_{turb}$} \\
\colhead{} & \colhead{} & \colhead{(K)} & \colhead{(cm$^{-2}$)} & \colhead{(au$^2$)} & \colhead{($\mu$M$_\oplus$)} & \colhead{(km/s)} & \colhead{(au)} & \colhead{(km/s)} & \colhead{(km/s)} & \colhead{(km/s)}}
\tablecolumns{11}
\startdata
\hline
\multicolumn{11}{l}{\textbf{Turbulent model ($\Delta v_{fit}$ fitted)}, jitter = 4.5 mJy} \\ 
v=2-1 & hot  & 1368(36) & 6.9(2.7)e18  & 0.0043(0.0003) & 0.03(0.01) & 103(4)    & 0.129(0.015) & 4.3(2.0) & 0.79 & 4.2(2.0) \\
v=1-0 & hot  & 1127(9)  & 8.7(0.3)e18  & 0.0110(0.0003) & 0.11(0.01) & 94(1)     & 0.153(0.003) & 5.1(0.2) & 0.72 & 5.1(0.2) \\
v=1-1 & hot  & 1112(36) & 2.1(0.6)e18  & 0.054(0.009)   & 0.13(0.04) & 95.9(7.8) & 0.15(0.02)   & 3.3(0.6) & 0.72 & 3.2(0.6) \\
v=0-0 & hot  & 981(13)  & 4.7(0.4)e18  & 0.091(0.008)   & 0.48(0.06) & 83.8(2.7) & 0.19(0.01)   & 3.8(0.3) & 0.67 & 3.7(0.3) \\
v=0-0 & warm & 439(9)   & 4.1(0.7)e17  & 1.26(0.15)    & 0.58(0.11) & 47.1(10.5)& 0.61(0.30)   & 1.2(0.2) & 0.45 & 1.1(0.2) \\
\hline
\multicolumn{11}{l}{\textbf{Thermal model ($\Delta v_{fit}$ fixed to $\Delta v_{th}$)}, jitter = 5.4 mJy} \\
v=2-1 & hot  & 1366(41) & 1.3(0.2)e18  & 0.024(0.002) & 0.04(0.01) & 115(5)    & 0.102(0.008) & -- & 0.79 & -- \\
v=1-0 & hot  & 1081(10) & 1.15(0.03)e18 & 0.078(0.002) & 0.10(0.01) & 95(1)   & 0.150(0.004) & -- & 0.71 & -- \\
v=1-1 & hot  & 1067(42) & 6.1(1.7)e17  & 0.25(0.02)  & 0.17(0.05) & 102(9)    & 0.13(0.02)   & -- & 0.70 & -- \\
v=0-0 & hot  & 966(15)  & 9.9(0.6)e17  & 0.48(0.02)  & 0.53(0.04) & 84.6(3.2) & 0.19(0.01)   & -- & 0.67 & -- \\
v=0-0 & warm & 436(11)  & 1.8(0.3)e17  & 3.0(0.2)    & 0.62(0.10) & 52.5(12.2)& 0.49(0.25)   & -- & 0.45 & -- \\
\hline
\enddata
\tablecomments{Errors in parentheses show the 0.16--0.84 posterior distribution percentiles. See Section \ref{sec: analysis} and Appendix \ref{app: model_details} for details on the fitting procedure. For reference to $\Delta v_{turb}$, the sound speed ranges from 1.3~km/s at $T = 440$~K up to 2.3~km/s at $T = 1400$~K. }
\end{deluxetable*}

\begin{figure*}
\centering
\includegraphics[page=1, width=\textwidth]{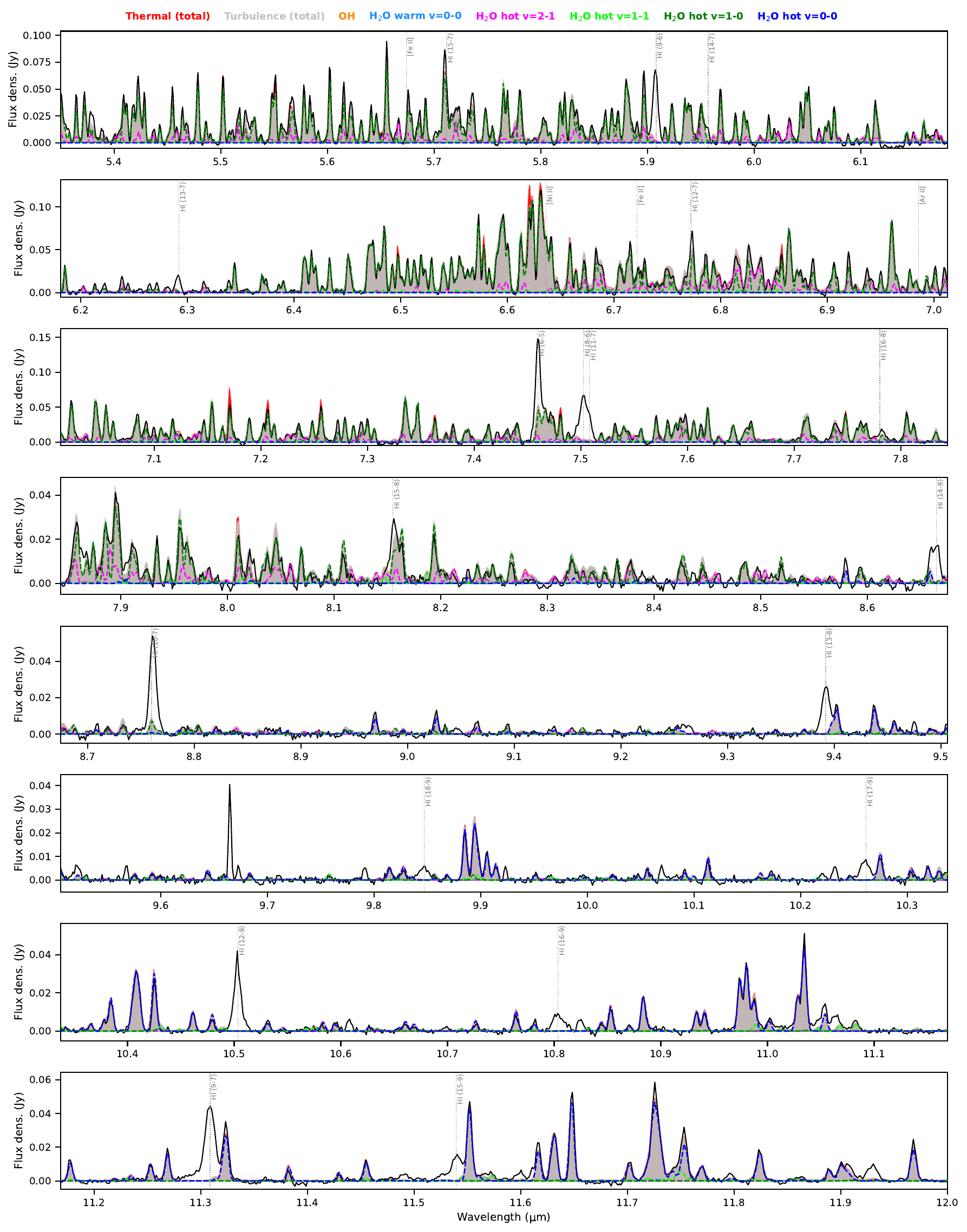}
\caption{Full fit results for CI~Tau. The total models from the ``turbulent'' and ``thermal'' fits reported in Table \ref{tab: results} are shown in silver and red, respectively: blended lines where transitions partly overlap become clearly visible in the excess red flux from the thermal model (see Section \ref{sec: analysis} for details). The individual water fit components (5 in total) are reported in different colors for the turbulent model, to illustrate their relative contribution across MIRI wavelengths.}
\label{fig: CITau_fullspec1}
\end{figure*}

\begin{figure*}
\addtocounter{figure}{-1}
\centering
\includegraphics[page=1, width=\textwidth]{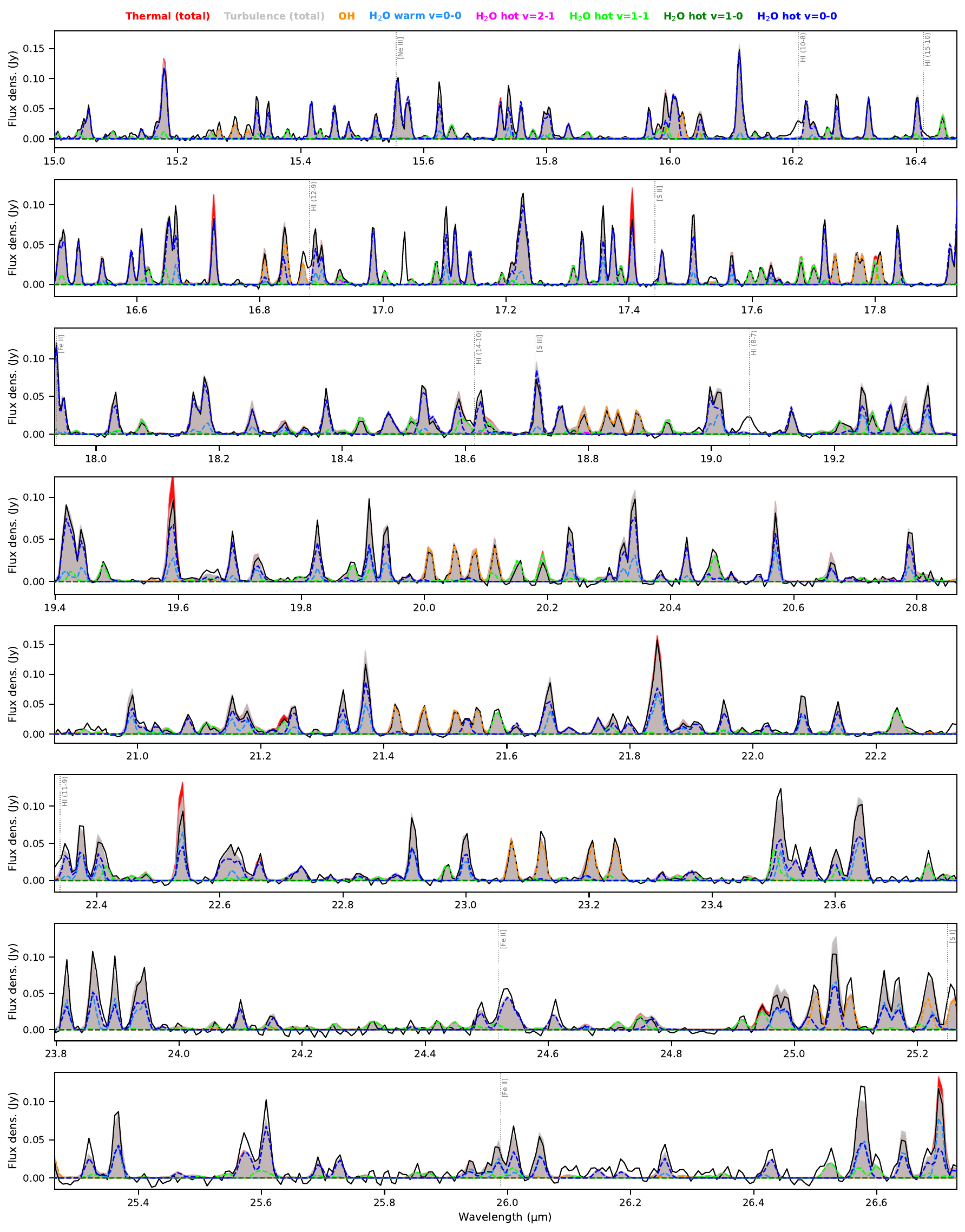}
\caption{Full fit results for CI~Tau \textit{(continued)}.}
\end{figure*}

\bibliography{water_turbulence.bib}{}
\bibliographystyle{aasjournal}

\end{document}